\documentclass[aps,prl,nofootinbib,twocolumn,superscriptaddress,preprintnumbers,floatfix]{revtex4-2}
\usepackage[nodisplayskipstretch]{setspace}
\usepackage{mathtools}
\usepackage{xcolor}
\usepackage{amssymb}
\usepackage{amsmath}
\usepackage[hidelinks]{hyperref}
\usepackage{graphicx}
\usepackage{breakurl}
\usepackage[english]{babel}
\newcommand{\Sym}{\operatorname{Sym}}
\newcommand{\bT}{\mathbf{T}}
\newcommand{\bD}{\mathbf{D}}
\newcommand{\bQ}{\mathbf{Q}}
\newcommand{\bC}{\mathbf{C}}
\newcommand{\bH}{\mathbf{H}}
\newcommand{\bJ}{\mathbf{J}}
\newcommand{\bK}{\mathbf{K}}
\newcommand{\bW}{\mathbf{W}}
\newcommand{\cS}{\mathcal{S}}
\newcommand\newcdot{\!\cdot\!}

\begin{document}

\title{\sffamily\bfseries All-Multiplicity Soft-Gluon Exponentiation and Connected Color Correlations in QCD}

\author{Aiwen Liu}
\affiliation{School of Physics and Shing-Tung Yau Center, Southeast University, Nanjing 210096, China}
\affiliation{Chien-Shiung Wu College, Southeast University, Nanjing 211102, China}

\author{Zhengwen Liu}
\affiliation{School of Physics and Shing-Tung Yau Center, Southeast University, Nanjing 210096, China}
\affiliation{Chien-Shiung Wu College, Southeast University, Nanjing 211102, China}

\author{Jia Zhang}
\affiliation{School of Physics and Shing-Tung Yau Center, Southeast University, Nanjing 210096, China}

\begin{abstract}
Multiple soft-gluon emission probes non-abelian structure and supplies universal input to precision predictions in perturbative QCD. We construct the tree-level soft current at leading power for arbitrary numbers of soft gluons and of massive or massless hard partons. The current exponentiates in terms of kernels, each linear in the color charge of a single hard parton. Universal weights give these kernels in closed form, and an operator recursion evaluates them with an exponential operation count without enumerating their factorially many commutator terms. We obtain explicit currents through seven gluons. We determine the connected four-gluon correlation for general hard processes, including the quartic term that quantifies Casimir-scaling violation for a color-singlet hard pair.
\end{abstract}
\maketitle

\noindent{\bf Introduction.}~Understanding soft radiation is essential for controlling infrared singularities and making precision predictions in perturbative QCD. At leading power, long-wavelength gluons cannot resolve a hard collision: their emission factorizes into a process-independent current that depends on the hard partons only through their momenta and color charges~\cite{Catani:1996vz,Catani:1999ss}. A single soft gluon couples through the eikonal current~\cite{Low:1958sn,Weinberg:1965nx}. Multiple soft gluons can interact, and successive emissions from one hard parton involve non-commuting color charges. How these emissions organize into color correlations is central to non-abelian infrared dynamics.

\vskip 4pt
Related color correlations enter both virtual corrections and real-emission contributions at higher orders. For massless hard partons, the soft anomalous dimension contains only color dipoles through two loops~\cite{Catani:1998bh,Aybat:2006mz,Becher:2009cu,Gardi:2009qi,Becher:2009qa-doi} and three- and four-parton correlations from three loops onward~\cite{Dixon:2009ur,Almelid:2015jia,Almelid:2017qju,Falcioni:2021buo,Duhr:2025cye,Gardi:2026zxs}. The complete three-loop result is also known for one massive parton and any number of massless partons~\cite{Liu:2022elt,Gardi:2025lws}. Non-abelian color correlations organize Wilson-line exponentiation into webs~\cite{Sterman:1981jc,Gatheral:1983cz,Frenkel:1984pz,Gardi:2010rn,Mitov:2010rp,Gardi:2011wa,Gardi:2013ita,Gardi:2021gzz}, break Casimir scaling through quartic invariants at four loops~\cite{Moch:2017uml,Moch:2018wjh,Henn:2019swt,vonManteuffel:2020vjv,Duhr:2022yyp}, and drive non-global logarithms~\cite{Dasgupta:2001sh,Banfi:2002hw,Becher:2023mtx,Becher:2026zon} and color evolution in parton showers~\cite{AngelesMartinez:2018cfz,Forshaw:2019ver,Platzer:2022jny,Forshaw:2025bmo,Chargeishvili:2026qke}. For precision calculations, squared soft currents supply subtraction counterterms at next-to-next-to-leading order (NNLO) and beyond~\cite{Somogyi:2005xz,Gehrmann-DeRidder:2005btv,Czakon:2010td,DelDuca:2016csb,Caola:2017dug,Magnea:2018hab,DelDuca:2024ovc,DelDuca:2025yph,Chen:2025kez}. Integrated squared currents enter soft functions, including those for massive partons at NNLO~\cite{Boughezal:2015eha,Liu:2024hfa,Liu:2025ldi,Agarwal:2026dnj}. Three and four real soft gluons first contribute at N$^3$LO~\cite{Anastasiou:2013srw,Li:2014afw,Zhu:2014fma,Li:2016ctv,Liu:2020wmp,Duhr:2022cob,Baranowski:2024ysi,Abreu:2026oxj,Buonocore:2026tsu} and N$^4$LO, respectively. Soft corrections to Higgs production are now being computed at N$^4$LO~\cite{Banik:2026zsf}.

\vskip 4pt
Explicit tree-level currents are known for two~\cite{Berends:1988zn,Catani:1999ss} and three~\cite{Catani:2019nqv} soft gluons, a soft quark--antiquark pair alone~\cite{Catani:1999ss} or with a soft gluon~\cite{DelDuca:2022noh,Catani:2022hkb}, and two pairs~\cite{Chen:2024hvp,Cieri:2026sbo}. The single-soft current is known through two loops for any number of massless hard partons~\cite{Bern:1998sc,Bern:1999ry,Catani:2000pi,Badger:2004uk,Li:2013lsa,Duhr:2013msa,Dixon:2019lnw}, through one loop with massive partons~\cite{Bierenbaum:2011gg}, and through three loops for two massless partons~\cite{Herzog:2023sgb,Chen:2023hmk}. The double-soft current is known at one loop for massless hard partons~\cite{Zhu:2020ftr,Catani:2021kcy,Czakon:2022dwk}. For four soft gluons, previous results include color-ordered soft factors~\cite{Berends:1988zn,Georgiou:2015jfa,McLoughlin:2016uwa,Zlotnikov:2017ahq}, a spanning set of color structures for the square without their kinematic coefficients~\cite{Frederix:2026lml}, and the color decomposition of the squared current for two hard partons~\cite{Catani:2019nqv}. The eikonal rules determine the current at every multiplicity~\cite{Berends:1988zn,Catani:1999ss}, but a direct expansion mixes soft-gluon interactions with attachment orderings that grow factorially and non-commuting color charges. Strong energy ordering provides a physical simplification: each gluon is emitted by the hard partons and the harder gluons~\cite{Bassetto:1983mvz,Catani:1984dp,Catani:1985xt,Dokshitzer:1991wu}. At comparable energies, this sequential description does not capture all correlations needed for precision predictions.

\vskip 4pt
We therefore isolate the correlations that cannot be built from products of lower-multiplicity emissions, without restricting relative soft energies. We give an explicit construction of the complete tree-level current for arbitrary numbers of soft gluons and of massive or massless hard partons. On each hard line, the current exponentiates into kernels carrying one color charge and retaining all soft-gluon interactions. Universal weights yield the kernels in closed form, and an operator recursion evaluates them with an exponential operation count without expanding their factorially many commutator terms. We obtain currents through seven gluons. Color reduction of the square, with products of lower-multiplicity correlations subtracted, yields the connected four-gluon correlation in $D$ dimensions, which requires only dipoles, quadrupoles and a quartic operator. This operator extends the two-parton color monster~\cite{Dokshitzer:1991wu} to general hard processes. For a color-singlet hard pair, its coefficient at arbitrary relative energies quantifies deviations from Casimir scaling, the proportionality of the connected correlations to the quadratic Casimir of the hard partons.

\vskip 4pt
\noindent{\bf The soft current.}~When the momenta $q_r$ of $m$ gluons $X=\{1,\ldots,m\}$ are scaled uniformly to zero, the tree amplitude for these gluons and $n$ massive or massless hard partons with momenta $p_i$ factorizes at leading power as
\begin{equation}
|\mathcal{M}_{n+m}\rangle\,\simeq\,(\mu^\epsilon g_s)^m\,\bJ(X)\,|\mathcal{M}_n\rangle\,,
\label{eq:factorization}
\end{equation}
where $g_s$ is the strong coupling and $\mu$ is the dimensional-regularization scale in $D=4-2\epsilon$. All momenta are taken to be outgoing. The hard amplitude $|\mathcal{M}_n\rangle$ is a color singlet in the joint color and spin space of the hard partons~\cite{Catani:1996vz}. The current $\bJ(X)$ acts on it only through the color charges $\bT_i^a$. For a single gluon of color $a$ and momentum $q$, the current $\bJ^{a\mu}=\sum_i\bT_i^a\,p_i^\mu/(p_i\cdot q)$ sums over emissions from the eikonal lines of the hard partons.

\begin{figure}[t]
\centering
\raisebox{-\dp\strutbox}{\includegraphics{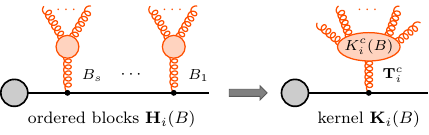}}
\caption{Exponentiation of the soft current on one hard line. The sum over all ways of emitting the soft gluons from the line in ordered blocks, each a single gluon or a soft subtree (\textit{left}), is the exponential of a sum of kernels (\textit{right}). Each kernel is a combination of nested commutators of blocks and couples to the line through a single color charge, as one gluon would. The arrow denotes the logarithm, and the gray disk represents the hard scattering.}
\label{fig:kernel}
\end{figure}

\vskip 4pt
Several gluons can combine through an off-shell soft subtree and attach to a hard line at one eikonal vertex (Figure~\ref{fig:kernel}, \textit{left}). The operator emitting a subset $B$ from line $i$ is a \emph{block}, $\bH_i(B)=\bT_i^a\,p_{i\rho}\mathcal{A}^{a\rho}(B)$, where $\mathcal{A}^{a\rho}(B)$ is the color-dressed Berends--Giele current~\cite{Berends:1987me,Duhr:2006iq} that uses Feynman gauge for the internal gluons and produces $B$ from one off-shell gluon of color $a$ and Lorentz index $\rho$. A single gluon $r$, of color $a_r$ and index $\mu_r$, gives $\bH_i(r)=\bT_i^{a_r}p_i^{\mu_r}$. For $|B|\ge2$, $\mathcal{A}^{a\rho}(B)$ includes the propagator $i/q_B^2$ with $q_B=\sum_{r\in B}q_r$. The blocks attach along the line in every order. With the eikonal invariants $x_{iB}=p_i\cdot q_B$, the current on one hard line is the ordered sum
\begin{equation}
\bJ_i(X)\,=\!\!\sum_{(B_1,\ldots,B_s)}\!\frac{\bH_i(B_1)\,\bH_i(B_2)\cdots\bH_i(B_s)}{x_{iB_1}\,x_{i(B_1\cup B_2)}\cdots x_{iX}}
\label{eq:ordered}
\end{equation}
over the ordered set partitions of $X$, with $B_1$ nearest the outgoing end of the line. The full current sums the products of the single-line currents over all distributions of the gluons among the hard lines~\cite{Berends:1988zn,Catani:1999ss}. Currents on different lines commute, whereas the charges of successive blocks on one line do not. With open Lorentz indices, the soft current is defined only up to terms proportional to $q_r^{\mu_r}$, which vanish on physical polarizations, and terms that vanish by color conservation. In the \emph{reduced form}, we remove only the longitudinal terms from each block.

\vskip 4pt
\noindent{\bf Exponentiation on each hard line.}~Our first main result explicitly constructs the complete tree-level current at arbitrary soft multiplicity and relative energies. In terms of single-line \emph{kernels} carrying one color charge each, the current takes the form
\begin{equation}
\begin{split}
\bJ(X)\,&=\sum_{\pi\in\Pi(X)}\Sym\big(\bK(B_1),\ldots,\bK(B_s)\big)\,,\\
\bK(B)\,&=\,\sum_{i}\bK_i(B)\,.
\end{split}
\label{eq:exponentiation}
\end{equation}
Here $\pi=\{B_1,\ldots,B_s\}$ runs over the set partitions $\Pi(X)$ of $X$, and $\Sym$ averages over the $s!$ orderings of its non-commuting arguments, so that the right-hand side is the term of $\exp\sum_B\bK(B)$ in which every gluon appears exactly once. The first relation also holds for $\bJ_i$ and $\bK_i$ on each line. It fixes $\bK_i(X)$ recursively, since all partitions except $\{X\}$ involve only lower-multiplicity kernels. The exponents of different lines add because their charges commute. The kernels are irreducible with respect to this decomposition, not one-particle irreducible. The nontrivial content of~\eqref{eq:exponentiation} is that each $\bK_i(B)$ is a linear combination of nested commutators of blocks on~line~$i$.

\vskip 4pt
Since $[\bT_i^a,\bT_i^b]=if^{abc}\bT_i^c$, every such kernel carries a single color charge of its line, as a single gluon does (Figure~\ref{fig:kernel}),
\begin{equation}
\bK_i(B)\,=\,\bT_i^c\,K_i^c(B)\,,
\label{eq:singlecharge}
\end{equation}
where $K_i^c(B)$ joins the colors of the gluons in $B$ through exactly $|B|-1$ structure constants, the maximum at tree level. This coefficient is common to quarks, antiquarks and gluons, and it retains the soft-gluon correlations at arbitrary relative energies. Kernels of two or more gluons are therefore maximally non-abelian. In an abelian theory they vanish, and~\eqref{eq:exponentiation} reduces to independent emission.

\vskip 4pt
For two disjoint sets of blocks, each in a fixed order, the eikonal identity~\cite{Gatheral:1983cz,Frenkel:1984pz,Laenen:2010uz} expresses the product of their weights in~\eqref{eq:ordered} as the sum of the weights of their shuffles, the interleavings that preserve both orders. By Ree's theorem~\cite{Ree:1958}, the logarithm of an ordered sum with such weights contains only nested commutators. Equivalently, the ordered sum is the matrix element of a semi-infinite straight Wilson line in the classical field of the Berends--Giele currents~\cite{Kotko:2016qxv,Kotko:2014aba,Cruz-Santiago:2015nxa}, and the kernels are the terms of its Magnus expansion. The same Lie-algebra structure underlies the effective multiple-emission vertices in non-abelian exponentiation of Wilson-line correlators~\cite{Gatheral:1983cz,Frenkel:1984pz,Gardi:2010rn,Mitov:2010rp,Gardi:2013ita,Vladimirov:2015fea}. Earlier constructions give an energy-ordered exponential for strongly ordered emission~\cite{Catani:1984dp,Catani:1985xt} and commutator decompositions of path-ordered exponentials~\cite{Lam:1996uy,Lam:1998tw}. Here we realize this structure explicitly for the complete tree-level soft current, combining the interacting Berends--Giele subtrees with universal attachment weights and a recursion for the kernels.

\vskip 4pt
\noindent{\bf Universal weights and recursion.}~The two-gluon kernel makes the separation between soft subtrees and their hard-line attachments explicit. On one hard line, subtracting the symmetrized product of single-emission kernels in~\eqref{eq:exponentiation} from the ordered current in~\eqref{eq:ordered} gives
\begin{equation}
\bK_i(12)\,=\,\frac{\bH_i(12)}{x_{i,12}}\,+\,\omega_2(x_{i1},x_{i2})\,\big[\bH_i(1),\bH_i(2)\big]\,.
\label{eq:K2}
\end{equation}
The reduced two-gluon block from the three-gluon vertex and the commutator weight are
\begin{equation}
\begin{split}
&\bH_i(12)\,=\,\frac{if^{a_1a_2c}\,\bT_i^c}{2\,q_1\newcdot q_2}\,\big[2p_i^{\mu_1}q_1^{\mu_2}-2p_i^{\mu_2}q_2^{\mu_1}\\
&\hskip 98pt-g^{\mu_1\mu_2}\,p_i\newcdot(q_1-q_2)\big]\,,\\
&\omega_2(x_{i1},x_{i2})\,=\,\frac{x_{i2}-x_{i1}}{2\,x_{i1}x_{i2}\,x_{i,12}}\,.
\end{split}
\label{eq:H12}
\end{equation}
Both terms in~\eqref{eq:K2} carry one hard color charge. Summing $\bK_i(12)$ over hard lines and restoring the symmetrized product in~\eqref{eq:exponentiation} reproduces the known two-gluon current~\cite{Catani:1999ss}. At arbitrary multiplicity, the blocks contain the soft subtrees and their attachment weights depend only on eikonal invariants. We expand $\bK_i(X)$ in left-nested commutators $[A_1,\ldots,A_s]=[\cdots[A_1,A_2],\ldots,A_s]$,
\begin{equation}
\begin{split}
\bK_i(X)\,=\!\!\sum_{(B_1,\ldots,B_s)}\!\!&\omega_s\big(x_{iB_1},\ldots,x_{iB_s}\big)\\
&\times\big[\bH_i(B_1),\ldots,\bH_i(B_s)\big]\,,
\end{split}
\label{eq:minimal}
\end{equation}
where the sum runs over ordered partitions with the lowest label of $X$ in $B_1$. This choice gives a minimal basis in the free Lie algebra on the blocks and fixes the coefficients uniquely. For each $s$, the same \emph{universal attachment weight} $\omega_s$ applies at every multiplicity. With $[A_1]=A_1$ and $\omega_1(x_{iX})=1/x_{iX}$, the two-gluon case gives~\eqref{eq:K2}.

\vskip 4pt
The weights admit a Laplace representation along the hard line,
\begin{equation}
\begin{split}
&\omega_s(x_{iB_1},\ldots,x_{iB_s})\\
&\quad=\int\limits_{[0,\infty)^s}\!d^s u\;e^{-\sum_jx_{iB_j}u_j}\;\frac{(-1)^{\alpha(u)}}{s}\binom{s-1}{\alpha(u)}^{\!-1}\,,
\end{split}
\label{eq:laplace}
\end{equation}
where $u_j$ are Laplace parameters labeling the block insertions along the hard line, and $\alpha(u)$ counts the ascents $u_j<u_{j+1}$. The integral converges for $\operatorname{Re}x_{iB_j}>0$, and its rational result defines the weights elsewhere by analytic continuation. In each ordered region, integrating the exponential gives the corresponding product of eikonal propagators in~\eqref{eq:ordered}. The coefficients in the resulting sum are given by Solomon's first Eulerian idempotent~\cite{Solomon:1968}, which projects products of non-commuting variables onto their commutator part. The integral is the Laplace form of the continuous Baker--Campbell--Hausdorff formula for the logarithm of time-ordered exponentials~\cite{MielnikPlebanski:1970,Strichartz:1987}. For single-gluon insertions through $s=4$, we recover the weights in~\cite{Lam:1998tw} after reversing the arguments and correcting the misprints discussed in~\cite{SoftGluons:I}.

\vskip 4pt
To evaluate the same kernels without expanding the ordered partitions, we use a recursion graded by the number $\ell$ of kernels commuted with a block,
\begin{equation}
\begin{split}
&x_{iX}\,\bK_i(X)\,=\sum_{\ell=0}^{|X|-1}\beta_\ell\,\boldsymbol{\Omega}_{i,\ell}(X)\,,\\
&\boldsymbol{\Omega}_{i,\ell}(X)\,=\!\sum_{\emptyset\neq S\subsetneq X}\!\big[\bK_i(S),\boldsymbol{\Omega}_{i,\ell-1}(X\setminus S)\big]\,,
\end{split}
\label{eq:recursion}
\end{equation}
starting from $\boldsymbol{\Omega}_{i,0}(X)=\bH_i(X)$. As in the Magnus expansion, the coefficients $\beta_\ell$ are the Taylor coefficients of $t/(1-e^{-t})$, given by the Bernoulli numbers. Terms with $|X\setminus S|<\ell$ vanish because the remaining $\ell-1$ kernels and the block each require at least one gluon. Skipping these terms, we compute all $2^m-1$ kernels on one hard line from the blocks using $m(3^{m-1}-2^{m-1})$ commutators, or $16\,472$ for $m=8$. The commutator expansion in~\eqref{eq:minimal} contains $94\,586$ terms for the eight-gluon kernel alone. When the Berends--Giele currents shared by all hard lines are included, the operator-level count remains exponential; it does not cover full color-chain expansion or explicit color-matrix evaluation.

\vskip 4pt
\noindent{\bf Explicit currents and limits.}~With the recursion, we obtain the color-space currents of four to seven gluons for massive or massless hard partons. Starting from the same Feynman rules, ordered sum and logarithm, two implementations independently yield identical coefficients. The reduced currents agree with the known two- and three-gluon results~\cite{Catani:1999ss,Catani:2019nqv}. At the kinematic points tested, we reproduce the soft limits of exact color-ordered tree amplitudes for every permutation of four to seven soft gluons. We prove that the reduced current obeys each gluon's Ward identity on color-singlet hard states at every multiplicity, with the other Lorentz indices open. Polarization sums in its square may therefore be taken as $-g^{\mu\nu}$ on these states, without auxiliary vectors. The Ward identity with open indices was known for two and three gluons~\cite{Catani:1999ss,Catani:2019nqv}. At arbitrary multiplicity, currents projected onto physical polarizations with auxiliary vectors were shown to be conserved~\cite{Catani:2019nqv}.

\vskip 4pt
For generic directions and physical polarizations, the current on a color-singlet hard state factorizes when groups of gluons are strongly ordered in energy. The product contains one current per group, with the softest on the left. Harder gluons act as additional emitters through their adjoint charges. We give the proofs, the coefficient of the highest possible collinear pole before polarization contraction, and the three- and four-gluon kernels in~\cite{SoftGluons:I}.

\vskip 4pt
\noindent{\bf The squared current and color correlations.}~The squared current records how soft radiation correlates the colors of the hard partons. We define $|\bJ(X)|^2=\bJ(X)^\dagger\bJ(X)$ by summing over soft-gluon colors and contracting the reduced current with its conjugate using $-g^{\mu\nu}$ for each gluon. The resulting operator acts on the full hard color space and agrees with the physical square between color-singlet states. The same partition structure as in~\eqref{eq:exponentiation} defines the \emph{connected correlations} $\bW(B)$ of the squared current recursively,
\begin{equation}
|\bJ(X)|^2\,=\!\sum_{\pi\in\Pi(X)}\!\Sym\big(\bW(B_1),\ldots,\bW(B_s)\big)\,.
\label{eq:square}
\end{equation}
Only dipoles and quadrupoles enter the connected correlations $\bW_m$ through $m=3$. A single gluon correlates pairs of hard partons through the color dipoles $\bD_{ij}=\bT_i\cdot\bT_j$, with $\bD_{ii}=C_i$ the quadratic Casimir of parton $i$: $\bW_1\equiv\bW(1)=-\sum_{i,j}\bD_{ij}\,p_i\cdot p_j/(x_{i1}x_{j1})$. In $\bW_2$ the dipoles are multiplied by the adjoint Casimir $C_A$~\cite{Catani:1999ss}, and in $\bW_3$ by $C_A^2$. A quadrupole first appears in $\bW_3$. Our three-gluon correlation agrees with the known result on the full hard color space~\cite{Catani:2019nqv,SoftGluons:III}.

\vskip 4pt
We extract $\bW_m$ by reducing the color operators in the square. The hard labels in the current and its conjugate are summed independently. When labels coincide, reordering non-commuting charges on the same parton generates contact terms. Before color reduction, each term of the squared $m$-gluon current contains at most $2m$ hard color charges. Explicit identities including contact terms for products of up to four charges appear in~\cite{Somogyi:2005xz,Czakon:2011ve,Almelid:2015jia,Catani:2019nqv,Becher:2023mtx}. At four gluons, we reduce products of up to eight charges in every representation and for every coincidence of the hard labels. One route uses a master identity valid at arbitrary multiplicity. It applies the Poincar\'e--Birkhoff--Witt decomposition to products of symmetrized groups of charges, yielding symmetrized products of nested commutators. For real momenta and a real symmetric polarization sum, only the color factors carry phases. Symmetrized products of an odd number of charges have purely imaginary coefficients, so these terms cancel in conjugate pairs (the even-charge rule). The other route uses explicit identities for all 37 classes of color graphs in the four-gluon square. We give the master identity and the required color identities in~\cite{SoftGluons:II}.

\vskip 4pt
\noindent{\bf Four soft gluons.}~Our second main result is the connected correlation of four soft gluons, for any number of massive or massless hard partons, at arbitrary relative energies and in any space-time dimension. In the reduced form and for any simple gauge group, three operator types suffice: the dipole, the color quadrupole and the quartic operator,
\begin{align}
\bW_4\,=\;&C_A^3\sum_{i,j}\bD_{ij}\,\cS^{\rm D}_{4,ij}\,+\,C_A\!\!\sum_{i,j,k,l}\!\bQ_{ijkl}\,\cS^{\rm Q}_{4,ijkl}
\nonumber\\
&+\sum_{i,j,k,l}\bC_{ijkl}\,\cS^{\rm C}_{4,ijkl}\,.
\label{eq:W4}
\end{align}
The sums run over all hard partons, with coincident labels included. The quadrupole and the quartic operator are given by
\begin{align}
& \bQ_{ijkl} = \tfrac{1}{2} f^{abe}f^{ecd}\big(\bT_k^a\{\bT_i^c,\bT_j^d\}\bT_l^b +\bT_l^b\{\bT_j^d,\bT_i^c\}\bT_k^a\big)\,,
\nonumber\\[0.3 em]
& \bC_{ijkl} = d_A^{abcd}\,\Sym\big( \bT_i^a,\bT_j^b,\bT_k^c,\bT_l^d\big)\,,
\label{eq:quartic}
\end{align}
with $d_A^{abcd}$ the full symmetrized trace of four adjoint generators, including the terms proportional to $\delta^{ab}\delta^{cd}$ and permutations. Products of two three-charge color tensors cancel in the full four-gluon square. Explicit subtraction in~\eqref{eq:square} then removes the products of two to four dipoles and of a dipole with a quadrupole in the full-trace basis, with all contact terms retained. Each four-gluon color factor has total degree eight in charges and structure constants. A connected contraction of six or more charges requires at least four structure constants. The even-charge rule thus leaves only two or four charges. Two charges give a dipole. At four charges, the connected tensors reduce to $C_A f^{abe}f^{ecd}$ and $d_A^{abcd}$ up to permutations, giving the quadrupole and quartic structures in~\eqref{eq:W4}. Both can correlate four hard partons through an open chain of two structure constants and a cyclic contraction of four, respectively. The quartic term first appears at four gluons. In $\mathrm{SU}(3)$, $d_A^{abcd}$ is proportional to $\delta^{ab}\delta^{cd}+\delta^{ac}\delta^{bd}+\delta^{ad}\delta^{bc}$. The quartic operator then reduces to symmetrized dipole products and contact terms. The combination weighted by $\cS^{\rm C}_{4,ijkl}$ remains in $\bW_4$ after the subtraction in~\eqref{eq:square}.

\vskip 4pt
Each coefficient function $\cS$ is at most quadratic in $D$ and rational in the scalar products formed from the soft momenta and the hard momenta selected by its indices. These functions are finite sums over soft-gluon permutations of products of current coefficients. The two color reductions agree coefficient by coefficient. In finite-field tests covering every coincidence pattern of the four hard labels, the square assembled from~\eqref{eq:square} matches direct color-matrix evaluations at rational kinematic points for several groups and dimensions.

\vskip 4pt
The effect of the quartic term is clearest for a color-singlet pair of hard partons, such as the $q\bar q$ pair in Drell--Yan production or the $gg$ pair in Higgs production by gluon fusion. Through three soft gluons, dividing each connected correlation by the quadratic Casimir $C_R$ of either hard parton removes all dependence on the representation $R$ (Casimir scaling)~\cite{Catani:2019nqv}. For hard partons $i,j$ in conjugate irreducible representations $R,\bar R$, the quadrupole in~\eqref{eq:quartic} annihilates their unique singlet. Projecting~\eqref{eq:W4} onto this state gives
\begin{equation}
\bW_4\,=\,C_RC_A^3\,w^{\rm D}_{ij}+2\,\frac{d_R^{abcd}d_A^{abcd}}{N_R}\,w^{\rm C}_{ij}\,,
\label{eq:twoparton}
\end{equation}
where $d_R^{abcd}$ is the symmetrized trace of four generators of $R$ and $N_R$ is the dimension of $R$. The same quartic invariant $d_R^{abcd}d_A^{abcd}/N_R$ enters the four-loop cusp anomalous dimension~\cite{Moch:2018wjh,Henn:2019swt,vonManteuffel:2020vjv}. Both kinematic functions are independent of $R$. In the full-trace basis of Eq.~(7.27) in~\cite{Catani:2019nqv}, $w^{\rm C}_{ij}$ is the color-monster function~\cite{Dokshitzer:1991wu}.

\vskip 4pt
The two-parton decomposition~\eqref{eq:twoparton} was inferred for general energy ratios in~\cite{Catani:2019nqv}, where the two functions were calculated for one soft gluon much harder than the other three. Our result~\eqref{eq:W4} determines both functions at arbitrary relative energies. We present both color reductions and the resulting functions in~\cite{SoftGluons:III}.

\vskip 4pt
At fixed momenta, replacing a $q\bar q$ singlet by a $gg$ singlet in $\mathrm{SU}(3)$ multiplies the dipole and quartic terms in~\eqref{eq:twoparton} by $C_A/C_F=9/4$ and $27/4$, respectively. These unequal factors break Casimir scaling. To isolate the violation in $\mathrm{SU}(N_c)$, we absorb the leading-color part of the quartic term into the dipole by adding $w^{\rm C}_{ij}/12$ to $w^{\rm D}_{ij}$. The remaining coefficient of $w^{\rm C}_{ij}$ is $C_F C_A/2$ for $q\bar q$ and $3C_A^2$ for $gg$~\cite{Catani:2019nqv}.

\vskip 4pt
The common dipole contribution then cancels in the difference of the Casimir-normalized singlet eigenvalues at fixed momenta, giving $W_4^{gg}/C_A-W_4^{q\bar q}/C_F=\tfrac52 C_A\,w^{\rm C}_{ij}$. Consider the four-dimensional example with massless hard partons and comparable soft energies (last row of Table~4 in~\cite{SoftGluons:III}). In $\mathrm{SU}(3)$, $W_4^{gg}/C_A$ exceeds $W_4^{q\bar q}/C_F$ by $9.35\%$. At the same point, the exact $w^{\rm C}_{ij}$ is about $0.091$ times the value extrapolated from the strongly ordered limit $E_1\ll E_2\ll E_3\ll E_4$.

\vskip 4pt
\noindent{\bf Conclusions.}~The construction organizes the complete tree-level soft current at every multiplicity into single-line kernels carrying one hard color charge. It applies at arbitrary relative soft energies, reproduces successive soft emission in the strongly ordered limit, and gives explicit currents through seven gluons. For four gluons, the new connected correlation includes a quartic contribution and combines with lower correlations to give the complete square for any number of massive or massless hard partons. These results provide exact soft limits for testing color evolution beyond leading color and strong ordering~\cite{AngelesMartinez:2018cfz,Forshaw:2019ver,Platzer:2022jny,Forshaw:2025bmo,Chargeishvili:2026qke}.

\vskip 4pt
This square is the tree-level four-gluon input to N$^4$LO soft functions, with phase-space integration still to be performed. Connecting its quartic part to the quartic-Casimir terms in the four-loop cusp anomalous dimension also requires loop corrections to lower-multiplicity currents~\cite{Catani:2019nqv,Moch:2017uml,Moch:2018wjh}. The same recursion and master identity offer a starting point for the five-gluon square, whose explicit color reduction we leave for future work. Beyond tree level, the construction must accommodate correlations between hard lines, as in the one-loop single-soft current~\cite{Catani:2000pi}.

\vskip 4pt
\noindent{\bf Data availability.}~Machine-readable kernels through seven soft gluons, coefficient functions of the connected correlations, and programs for evaluating currents and their squares are available on Zenodo~\cite{SoftGluons:Zenodo}.

\vskip 4pt
\noindent{\bf Acknowledgments.}~ZL thanks Xinguang Chen, Vittorio Del Duca, Claude Duhr, Einan Gardi and Rayan Haindl for fruitful collaborations on this topic and is especially grateful to Claude for introducing him to the subject and generously sharing his ideas. This work was supported in part by the Start-up Research Fund of Southeast University (No.\,RF1028624160). Large language models (primarily \mbox{GPT-5.5} and Kimi~K3) were used under the authors' direction to help formulate Lie algebra identities, develop and check their proofs, write verification code, search the literature, and edit the manuscript. The authors take full responsibility for the results and the final manuscript.

\makeatletter
\let\auto@bib@innerbib\@empty
\let\auto@bib\@empty
\makeatother

\providecommand{\href}[2]{#2}\begingroup\raggedright\endgroup

\end{document}